%% file: main.tex
\RequirePackage[T1]{fontenc}
\documentclass[10pt,conference]{IEEEtran}
\IEEEoverridecommandlockouts

\usepackage{cite}
\usepackage{url}
\usepackage{booktabs}
\usepackage{tabularx}
\newcolumntype{L}{>{\raggedright\arraybackslash\hspace{0pt}}X}

\title{Independent Rebuilding of Rust Crates: An Empirical Study}
\author{\IEEEauthorblockN{Chenye Ni\IEEEauthorrefmark{1},
Valerio Terragni\IEEEauthorrefmark{1},
Jens Dietrich\IEEEauthorrefmark{2},
Elliott Wen\IEEEauthorrefmark{1}}
\IEEEauthorblockA{\IEEEauthorrefmark{1}University of Auckland, Auckland, New Zealand}
\IEEEauthorblockA{\IEEEauthorrefmark{2}Victoria University of Wellington, Wellington, New Zealand}}

\begin{document}
\IEEEpubid{\makebox[\columnwidth]{\parbox{\columnwidth}{\scriptsize Accepted at the 34th IEEE International Conference on Software Analysis, Evolution and Reengineering (SANER 2027). \copyright~2027 IEEE. Personal use of this material is permitted. Permission from IEEE must be obtained for all other uses, in any current or future media, including reprinting/republishing this material for advertising or promotional purposes, creating new collective works, for resale or redistribution to servers or lists, or reuse of any copyrighted component of this work in other works.}}\hspace{\columnsep}\makebox[\columnwidth]{}}
\maketitle
\IEEEpubidadjcol

\begin{abstract}
\input{sections/00-abstract}
\end{abstract}

\begin{IEEEkeywords}
Reproducible builds, independent rebuilding, software supply chain security, Rust, Cargo, crates.io
\end{IEEEkeywords}

\input{sections/01-introduction}
\input{sections/02-background}
\input{sections/03-study-design}
\input{sections/04-rq1}
\input{sections/05-rq2}
\input{sections/06-discussion}
\input{sections/07-threats-to-validity}
\input{sections/08-related-work}
\input{sections/09-conclusion}
\input{sections/10-data-availability}

\bibliographystyle{IEEEtran}
\bibliography{references}

\end{document}

%% file: sections/00-abstract.tex
The XZ Utils backdoor showed that official source release archives can contain content absent from the project's repository. Rust packages are likewise distributed as source archives through crates.io, yet whether these published artifacts correspond to the public source code is not verified. Independent rebuilding verifies this correspondence by repackaging the public source and comparing the result with the published artifact, but no systematic study has examined how many crates.io artifacts automated independent rebuilding can reproduce, or where differences come from when it cannot. We sample 20,000 releases from crates.io, stratified by download count, rebuild them with OSS-Rebuild, analyze each difference between rebuilt and published artifacts, and test our explanations by repackaging under adjusted conditions. Only 10.3\% of releases are reproduced byte for byte; 68.6\% of runs stop before comparison, mostly while locating the source code, determining the toolchain, or preparing the dependency index. Of the remaining 4,229 releases whose bytes differ, 1,717 differ only in archive properties, such as timestamps, or in the recorded commit identifier. Most other differences stem from mismatched packaging conditions, most commonly the Cargo version, followed by dependency resolution and checkout settings; some can be eliminated only with inputs from outside the public repository, such as the lockfile used at publication or the publisher's local changes. These results indicate that verifying published artifacts on crates.io through independent rebuilding is limited mainly by the difficulty of recovering the packaging conditions at publication: public information does not fully record these conditions, and the rebuilding tool fails to infer them accurately.

%% file: sections/01-introduction.tex
\section{Introduction}
\label{sec:introduction}

In March 2024, a backdoor was discovered in the open-source compression tool XZ Utils. Part of the build code that triggered the backdoor existed only in the project's published source archives and not in its Git repository, so reviewing the repository's source code alone could not reveal it~\cite{freund2024xz}.

Detecting such problems requires verifying that a published artifact was indeed generated from the public source code. A direct way to do so is independent rebuilding: a third party rebuilds the artifact from the public source code and compares the result with the published artifact. It rests on the principle of reproducible builds, that the same source code under the same conditions should produce the same artifact~\cite{lamb2022reproducible}. Such verification has been carried out on npm~\cite{goswami2020npm}, PyPI~\cite{dietrich2026snakeoil}, and Maven~\cite{keshani2024aroma}, where only a fraction of the artifacts could be reproduced and many differences were traced to the versions of build tools such as transpilers and packaging tools.

The Rust ecosystem needs the same kind of verification. Rust has grown rapidly in recent years and has been the most admired language in the Stack Overflow Developer Survey year after year~\cite{stackoverflow2025survey}. The dependencies of Rust projects are downloaded by Cargo from crates.io by default~\cite{cargo-book}, which hosts more than 300,000 packages and has served more than 450 billion downloads~\cite{cratesio-home}. If one of these published artifacts were implanted with malicious code, as the XZ Utils archive was, every project that depends on it would be affected.

There is reason to expect crates.io to fare better. A crate is a source archive that Cargo packages from the source code: the source files are included as they are, without transpilation or compilation. A cross-ecosystem study also found that, with the source code and toolchain fixed and only environmental factors such as time and file order varied, all Cargo packages in its sample produced identical output on every packaging run~\cite{benedetti2025reproducible}. However, Cargo packages the publisher's working directory, can also package uncommitted changes, and generates the manifest and lockfile written into the archive at packaging time~\cite{cargo-book}, and the archive does not record the Cargo version used for packaging, whereas a PyPI wheel can record its packaging tool and version~\cite{dietrich2026snakeoil}. All of these can make a rebuild differ, but how many published crates can actually be reproduced, and where the differences come from when they cannot, has to the best of our knowledge not been measured.

We therefore conduct an empirical study of independent rebuilding on crates.io. We randomly sample 20,000 releases from crates.io, stratified by download count, and rebuild them with Google's OSS-Rebuild~\cite{ossrebuild-blog}. For releases whose rebuilt artifacts are obtained, we compare the rebuilt and published artifacts both in raw bytes and after standardizing archive properties such as timestamps. For releases that do not match, we analyze the source of each difference and test our analysis by adjusting packaging conditions and repackaging. We answer two research questions:

\begin{itemize}
\item \textbf{RQ1} What proportion of published Rust artifacts can automated independent rebuilding reproduce?
\item \textbf{RQ2} How do differences between rebuilt and published artifacts arise?
\end{itemize}

The results fall short of this expectation: OSS-Rebuild reproduces only 10.3\% of the releases. 68.6\% of the runs stop before comparison, for reasons including the inability to obtain or locate the source code, an unsuitable selected toolchain, and an incomplete dependency index. Among the remaining 4,229 releases whose bytes differ from the published artifacts, 1,717 differ only in archive properties, such as timestamps, or in the recorded commit identifier. Most of the other differences stem from differences between the packaging conditions used for rebuilding and those at publication, most commonly in the Cargo version, followed by dependency resolution and checkout settings. Some differences can be eliminated only with inputs from outside the public repository, such as the lockfile used at publication and the publisher's local changes.

The main contributions of this paper are as follows:

\begin{itemize}
\item We conduct an empirical study of independent rebuilding focused on crates.io, measuring how many published artifacts an existing automated tool can reproduce and where runs stop when rebuilding cannot be completed.
\item We systematically analyze how differences between rebuilt and published artifacts arise, trace them to the packaging conditions at publication, and test these explanations by adjusting conditions and repackaging.
\item During the study, we submitted 50 pull requests and reported 14 issues to OSS-Rebuild; 28 of the pull requests have been merged.\footnote{To comply with the double-blind review process, we do not disclose the identifiers or links of these pull requests.}
\end{itemize}

%% file: sections/02-background.tex
\section{Background and Terminology}
\label{sec:background}

\subsection{Rust Projects and Cargo}
\label{sec:projects}

Cargo, Rust's official build tool and package manager, is distributed with the Rust toolchain and shares its version number. Every package managed with Cargo has a \texttt{Cargo.\allowbreak{}toml} file in its source directory. This project manifest records the package's name, version, and dependencies, and can also configure build targets such as libraries, executables, and examples~\cite{cargo-book}.

When declaring dependencies in the manifest, developers typically specify dependency names and permitted version ranges, and Cargo selects concrete versions that satisfy these requirements. For dependencies on crates.io, Cargo queries the registry's \emph{index}. The index records each package's published versions and the dependencies required by each version. Cargo must select versions not only for dependencies listed in the manifest, but also for the packages on which those dependencies rely, ultimately finding a combination that satisfies all requirements. This process is called \emph{dependency resolution}~\cite{cargo-book}.

After resolving dependencies for the first time, Cargo writes the selected version of each dependency to a lockfile, \texttt{Cargo.\allowbreak{}lock}. In subsequent builds or packaging runs, Cargo normally continues to use the locked versions; even if newer compatible versions appear on crates.io, it does not automatically substitute them~\cite{cargo-book}.

A project can also contain multiple packages. Developers can manage them together as a \emph{workspace}, listing its members and shared settings, such as versions and dependencies, in the root \texttt{Cargo.\allowbreak{}toml}. Each member retains its own source code and manifest, and can declare that it inherits these shared settings. Members share the \texttt{Cargo.\allowbreak{}lock} at the workspace root, but each member can be packaged and published separately~\cite{cargo-book}.

\subsection{Packaging and Publication}
\label{sec:packaging}

Developers publish packages to crates.io with \texttt{cargo publish}~\cite{cargo-book}. Before uploading, Cargo generates a source archive with the \texttt{.crate} extension, stored as a gzip-compressed tar file. Developers can also run \texttt{cargo package} separately to perform the same packaging process without uploading the resulting local archive.

Packaging begins by reading the package and workspace configuration. Cargo checks the manifest and prepares dependency information, then determines which project files to include in the archive; for projects in Git repositories, files ignored by Git are excluded by default. In addition to collecting project files, Cargo prepares a manifest for publication, a lockfile, and version-control information for the archive~\cite{cargo-book} (Table~\ref{tab:files}):

\begin{table}[!t]
\caption{Files prepared for publication}
\label{tab:files}
\centering
\footnotesize
\begin{tabularx}{\linewidth}{@{}>{\hsize=.76\hsize}L >{\hsize=1.24\hsize}L@{}}
\toprule
File in the archive & Processing during packaging \\
\midrule
\texttt{Cargo.\allowbreak{}toml.\allowbreak{}orig} & Stores the original \texttt{Cargo.\allowbreak{}toml} from the source directory under this name. \\
\texttt{Cargo.\allowbreak{}toml} & Generates a manifest for publication from the original \texttt{Cargo.\allowbreak{}toml}, fills in the concrete settings inherited from the workspace, and removes local paths from dependencies. \\
\texttt{Cargo.\allowbreak{}lock} & Prepares locked dependency selections for the published package; inclusion depends on the Cargo version's rules and the packaging options. \\
\texttt{.cargo\_\allowbreak{}vcs\_\allowbreak{}info.\allowbreak{}json} & Generated when version-control information is available and records the commit identifier. Depending on the Cargo version, it may also contain the package's path within the repository and a marker for uncommitted changes. \\
\bottomrule
\end{tabularx}
\end{table}

These files and the selected project files form the \texttt{.crate} archive. Users who download the package with the corresponding name and version from crates.io receive this archive.

\subsection{Independent Rebuilding and Comparison with OSS-Rebuild}
\label{sec:rebuilding}

OSS-Rebuild is an automated independent rebuilding tool~\cite{ossrebuild-repo}. Given a Rust package name and version, it retrieves the published artifact and associated metadata from crates.io, locates the source repository, determines the commit and package directory to use, and infers the Cargo version from publication records and features of the manifest and lockfile. These choices form the \emph{rebuild strategy} used for execution.

The strategy must also determine which registry index Cargo will use for dependency resolution. The crates.io index is maintained in a Git repository that is updated as packages are published~\cite{cargo-book}. Selecting a historical commit in this repository retrieves the package versions and dependency information listed at that time. OSS-Rebuild can thus supply Cargo with a historical index rather than the latest index at rebuild time. In the version used in this study, when the published package includes \texttt{Cargo.\allowbreak{}lock}, OSS-Rebuild uses the lockfile and registry records to search for a historical index; otherwise, it uses the index current at rebuild time.

Once a strategy has been formed, OSS-Rebuild prepares the source code, toolchain, and dependency index in a container, enters the selected package directory, and runs \texttt{cargo package -{}-no-\allowbreak{}verify}. This command generates a \texttt{.crate} archive but skips the subsequent compilation check. OSS-Rebuild then collects the archive from the output directory as the rebuilt artifact.

After obtaining a rebuilt artifact, OSS-Rebuild compares it with the artifact published on crates.io. It checks whether the raw bytes are identical, and also compares the two archives after standardizing archive properties such as timestamps and masking the commit identifier in the version-control information, a process called \emph{stabilization}. We distinguish five outcomes according to whether a rebuild strategy is formed, whether an artifact is obtained, and the comparison result (Table~\ref{tab:outcome-definitions}):

\begin{table}[!t]
\caption{Independent rebuild outcome definitions}
\label{tab:outcome-definitions}
\centering
\footnotesize
\begin{tabularx}{\linewidth}{@{}>{\hsize=.80\hsize}L >{\hsize=1.20\hsize}L@{}}
\toprule
Outcome & Definition \\
\midrule
Inference failure & No rebuild strategy is formed. \\
Build failure & A strategy is formed, but no comparable rebuilt artifact is obtained. \\
Byte match & The raw bytes of the rebuilt and published artifacts are identical. \\
Match after stabilization & The raw bytes differ, but the artifacts match after stabilization. \\
Mismatch after stabilization & The artifacts still differ after stabilization. \\
\bottomrule
\end{tabularx}
\end{table}

%% file: sections/03-study-design.tex
\section{Study Design}
\label{sec:study-design}

\subsection{Dataset Sampling}
\label{sec:sampling}

The unit of analysis is a release, identified by a package name and version number. We use the crates.io database snapshot~\cite{cratesio-data} dated 2026-08-19, which contains 319,003 packages and 2,918,499 releases, as the sampling frame.

To cover packages with different levels of popularity, we rank packages by their cumulative download counts in the snapshot, from lowest to highest, and divide them into four groups containing approximately equal numbers of packages. Each release belongs to its package's group. We then randomly sample 5,000 distinct releases from all releases in each group. The final sample contains 20,000 releases from 17,942 packages, with publication dates spanning 2014-11-20 to 2026-08-19.

\subsection{Rebuild Execution}
\label{sec:execution}

We use OSS-Rebuild~\cite{ossrebuild-repo} commit \texttt{8973ed9b2055} (2026-06-29) and execute rebuilds on a server through its \texttt{run-\allowbreak{}bench attest -{}-local} command. The server runs x86-64 Linux and has two Intel Xeon Platinum 8580 processors, totaling 120 physical cores, and approximately 2 TiB of memory.

We adapt OSS-Rebuild's data access to read the sample's published artifacts locally, together with registry metadata from the database snapshot used for sampling. Published artifacts are downloaded from crates.io and checked against the file sizes and SHA-256 hashes recorded in the snapshot. Source repositories, Rust toolchains, and dependency indexes are also supplied through local mirrors or caches. For releases that would otherwise use the current index, we fix the index state to 2026-08-19, the date of the sampling snapshot, to prevent newly published dependencies from changing resolution results during execution.

OSS-Rebuild infers and saves a strategy for each release. Releases with successfully inferred strategies are rebuilt in parallel using those strategies. Containers use OSS-Rebuild's default Alpine 3.21 base image, with external network access disabled. Packaging takes place within the containers, with a timeout of 30 minutes.

To support subsequent analysis, we extend OSS-Rebuild's execution records to retain logs and diagnostic messages for each release. For rebuilt artifacts that are successfully obtained, we save the archives and record both raw-byte and post-stabilization comparison results against the published artifacts. Strategy inference, stabilization, and match decisions retain the implementation in the selected commit. All runs are summarized using the five outcomes defined in Section~\ref{sec:rebuilding}.

%% file: sections/04-rq1.tex
\section{Rebuild Outcomes}
\label{sec:rq1}

Using raw-byte equality between the published and rebuilt artifacts as the criterion for successful reproduction, OSS-Rebuild reproduces 2,054 of the 20,000 sampled releases, or 10.3\%. Table~\ref{tab:outcomes} summarizes all execution outcomes.

\begin{table}[!t]
\caption{Independent rebuild outcomes for 20,000 releases}
\label{tab:outcomes}
\centering
\footnotesize
\begin{tabularx}{\linewidth}{@{}L r r@{}}
\toprule
Outcome & Releases & Share of all samples \\
\midrule
Inference failure & 6,609 & 33.0\% \\
Build failure & 7,108 & 35.5\% \\
Byte match & 2,054 & 10.3\% \\
Match after stabilization & 1,717 & 8.6\% \\
Mismatch after stabilization & 2,512 & 12.6\% \\
\midrule
Total & 20,000 & 100\% \\
\bottomrule
\end{tabularx}
\end{table}

Most attempts that did not reproduce the published artifact stopped before artifact comparison. Inference and build failures account for 13,717 releases, or 68.6\% of the sample. These runs produced no comparable rebuilt artifact, unlike runs that obtained an artifact whose bytes differed from the published one.

We initially classify failed releases using diagnostic messages and build logs, then investigate the causes by checking OSS-Rebuild's implementation, as well as the repository records, manifests, toolchains, or dependency indexes involved in the reported errors. Each failed release is assigned to one execution obstacle. Table~\ref{tab:obstacles} lists these obstacles and representative log phrases.

\begin{table*}[!t]
\caption{Execution obstacles for 13,717 failed releases}
\label{tab:obstacles}
\centering
\footnotesize
\begin{tabularx}{\linewidth}{@{\extracolsep{0pt plus 1pt}}p{.082\textwidth} >{\hsize=.94\hsize}L >{\hsize=1.06\hsize}L r@{}}
\toprule
Stage & Execution obstacle & Representative log phrases & Releases \\
\midrule
Inference & No source repository URL found & \texttt{No repo URL} & 1,301 \\
Inference & Source repository retrieval failed & \texttt{clone failed}; \texttt{opening local repository mirror} & 1,245 \\
Inference & The repository searched differs from the one recorded in the published package & \texttt{no valid git ref} & 268 \\
Inference & No commit or package directory satisfies the name and version requirements, or manifest reading or parsing failed & \texttt{no git ref}; \texttt{no valid git ref}; \texttt{file not found}; \texttt{toml: table \ldots{} already exists} & 1,806 \\
Inference & No suitable version found in OSS-Rebuild's built-in Rust release table & \texttt{no Rust release found} & 992 \\
Inference & The selected historical Rust toolchain is incompatible with the build container & \texttt{rust version unsupported in MUSL builds} & 393 \\
Inference & Historical dependency index lookup from lockfile and time information failed & \texttt{no packages found at publish time}; \texttt{no commits found before publish time} & 604 \\
Build & Dependency source retrieval or dependency manifest reading failed & \texttt{failed to load source for dependency}; \texttt{failed to read \ldots{} Cargo.\allowbreak{}toml} & 145 \\
Build & No package or version combination satisfies the dependency requirements & \texttt{no matching package named}; \texttt{failed to select a version} & 4,373 \\
Build & The selected Cargo does not support the Rust 2024 edition declared in the manifest & \texttt{feature \textasciigrave{}edition2024\textasciigrave{} is required} & 1,857 \\
Build & Manifest or lockfile parsing failed, or workspace configuration is missing or inconsistent & \texttt{failed to parse manifest}; \texttt{failed to parse lock file}; \texttt{failed to find a workspace root} & 124 \\
Build & Cargo configuration is incompatible with the selected version or invocation & \texttt{could not load config key}; \texttt{is replaced with non-\allowbreak{}remote-\allowbreak{}registry source} & 8 \\
Build & Cargo stopped packaging because the working directory contains uncommitted changes & \texttt{changes that were not yet committed into git} & 103 \\
Build & A file specified in the manifest is missing, or a dependency lacks the version required for publication & \texttt{does not appear to exist}; \texttt{must have a version specified when packaging} & 42 \\
Build & Toolchain startup failed, or file operations encountered system limits & \texttt{invalid toolchain name}; \texttt{Filename too long} & 9 \\
Build & Packaging completed, but OSS-Rebuild did not collect the artifact from the output directory & \texttt{Packaged \ldots{}} followed by \texttt{cp: can't stat} or \texttt{accessing rebuild artifact} & 447 \\
\midrule
Total &  &  & 13,717 \\
\bottomrule
\end{tabularx}
\end{table*}

Consider the dependency resolution failures in Table~\ref{tab:obstacles}: 4,092 of the 4,373 releases stopped because the historical index supplied by OSS-Rebuild omitted required dependencies. To reduce the data prepared and transferred for each rebuild, OSS-Rebuild trims the historical index to the package names in the published package's \texttt{Cargo.\allowbreak{}lock}, retaining only their index records. Cargo generates this lockfile for an individual published package, so it need not include dependencies of other members in the same workspace. Rebuilding, however, takes place in the source workspace. When preparing the shared lockfile, Cargo may also need to resolve other members' dependencies, and therefore stops when the trimmed index lacks their records. Another 447 releases completed packaging, but their archives were written somewhere other than the path expected by OSS-Rebuild. Because OSS-Rebuild did not collect the generated files, these runs were counted as build failures. These cases show that execution failures reflect obstacles encountered by the automated workflow; they do not establish that the corresponding published packages are unreproducible.

%% file: sections/05-rq2.tex
\section{Sources of Differences}
\label{sec:rq2}

Among releases for which rebuilt artifacts were obtained, 4,229 differ from the published artifacts in their raw bytes (including 1,717 that match after stabilization and 2,512 that still differ after stabilization). This section investigates the differences and how they arise.

We inspect the compression and archive properties of each artifact pair and compare their contents file by file, recording additions, deletions, and content changes. We then explain these differences using the implementations of Cargo and OSS-Rebuild, execution records, and the history of the source repositories and the registry index. We test these explanations by adjusting rebuild inputs and packaging again. Table~\ref{tab:locations} summarizes the locations and main forms of the differences.

\begin{table}[!t]
\caption{Locations of differences between published and rebuilt artifacts}
\label{tab:locations}
\centering
\footnotesize
\begin{tabularx}{\linewidth}{@{\extracolsep{0pt plus 1pt}}>{\hsize=.78\hsize}L >{\hsize=1.22\hsize}L r@{}}
\toprule
Difference location & Main observations & Releases \\
\midrule
Compression and archive properties & Different gzip headers, or different compressed output for identical tar archives; differences in tar header format, timestamps, ownership, permissions, or file order & 2,941 \\
\texttt{Cargo.\allowbreak{}toml} & Differences in field contents, field order, or textual representation in the manifest for publication & 1,351 \\
\texttt{Cargo.\allowbreak{}toml.\allowbreak{}orig} & Differences in the contents of the original manifest retained during packaging & 408 \\
\texttt{Cargo.\allowbreak{}lock} & Differences in lockfile presence, locked dependencies, or file format & 1,056 \\
\texttt{.cargo\_\allowbreak{}vcs\_\allowbreak{}info.\allowbreak{}json} & Differences in file presence, commit identifier, package path, dirty marker, or textual representation & 710 \\
Other project files & Additions, deletions, or content changes in source files, documentation, and examples & 853 \\
\bottomrule
\end{tabularx}
\end{table}

A release can have more than one type of difference, so the row counts overlap. We first describe the differences handled by stabilization, then analyze the file differences that remain afterward.

\subsection{Differences Handled by Stabilization}
\label{sec:stabilization}

During packaging, Cargo first writes files to a tar archive and then compresses it with gzip to produce a \texttt{.crate} file. Thus, even when two artifacts contain the same files with identical contents, differences in compression or the properties recorded in tar can make their raw bytes differ. We observe such differences in 2,941 releases, as detailed in Table~\ref{tab:archive}.

\begin{table}[!t]
\caption{Differences in compression and archive properties}
\label{tab:archive}
\centering
\footnotesize
\begin{tabularx}{\linewidth}{@{}L r@{}}
\toprule
Difference & Releases \\
\midrule
Different gzip header information & 5 \\
Identical tar data but different gzip-compressed output & 97 \\
Different file modification times & 2,831 \\
Different file owner user IDs & 383 \\
Different file owner group IDs & 382 \\
Different file permissions & 227 \\
Different tar header formats & 30 \\
Different file order within the archive & 64 \\
\bottomrule
\end{tabularx}
\end{table}

A release can have more than one type of difference, so the row counts overlap.

For 97 releases, decompressing the two artifacts with gzip yields identical tar data; the differences occur only in the compressed output. gzip can encode the same data in different ways, so different compression implementations or parameters can produce different compressed bytes. Another 5 releases have different gzip header information. These headers contain fields such as the operating system identifier, whose values can vary with the compression implementation and platform.

tar also records properties such as file modification times, owner user and group IDs, and permissions. Inspection of Cargo's implementation shows that timestamps can come from source files' modification times or the time of packaging, or can be fixed values written by Cargo; ownership and permissions may be taken directly from files on disk. Consequently, identical file contents can be archived with different values when packaging times or local file properties differ. Cargo also determines the tar header format and the order in which files are written. Changes to these rules likewise change the archive bytes.

All of these differences fall within OSS-Rebuild's stabilization process. OSS-Rebuild decompresses both artifacts, standardizes the timestamps, ownership, permissions, header format, and file order recorded in tar, writes new tar archives, and compresses them using the same gzip method. These differences no longer affect the comparison after this processing.

OSS-Rebuild also replaces the commit identifiers in both \texttt{.cargo\_\allowbreak{}vcs\_\allowbreak{}info.\allowbreak{}json} files with the same placeholder value and writes the files using the same JSON representation. If the changes between two commits affect only files excluded from the archive, the packaged files can be identical even though the recorded commit identifiers differ. Replacing these identifiers removes their effect on the comparison; other fields, such as the package path and dirty marker, retain their original values.

After stabilization, the rebuilt and published artifacts match for 1,717 releases. The remaining 2,512 releases still have differences in packaged files. The following subsections analyze how these differences arise.

\subsection{File Differences Caused by Cargo Versions}
\label{sec:cargo-versions}

Packaging the same source code with different Cargo versions can produce different manifests, lockfiles, and version-control information. We identify Cargo version as one cause of packaged-file differences in 1,314 releases. Table~\ref{tab:cargo} lists the affected components.

\begin{table}[!t]
\caption{Packaged-file differences caused by Cargo versions}
\label{tab:cargo}
\centering
\footnotesize
\begin{tabularx}{\linewidth}{@{\extracolsep{0pt plus 1pt}}>{\hsize=.86\hsize}L >{\hsize=1.14\hsize}L r@{}}
\toprule
Affected component & Main observations & Releases \\
\midrule
\texttt{Cargo.\allowbreak{}toml} & Differences in automatically added fields, field order, and textual representation & 1,237 \\
Inclusion of \texttt{Cargo.\allowbreak{}lock} & One artifact contains a lockfile and the other does not & 95 \\
Format of \texttt{Cargo.\allowbreak{}lock} & Differences in lockfile format version and the representation of dependency information & 47 \\
\texttt{.cargo\_\allowbreak{}vcs\_\allowbreak{}info.\allowbreak{}json} & Differences in whether the file is generated or includes the package path field & 85 \\
\bottomrule
\end{tabularx}
\end{table}

A release can have more than one type of difference, so the row counts overlap.

The manifest for publication is the most frequently affected file. When generating it from the source \texttt{Cargo.\allowbreak{}toml}, Cargo adds fields and applies its own rules for field order and text formatting. These rules change with Cargo and the TOML libraries it uses. For example, starting with Cargo 1.60, arrays with multiple elements are written across multiple lines rather than on a single line. Different Cargo versions can therefore generate different \texttt{Cargo.\allowbreak{}toml} files from the same original manifest.

Lockfile differences concern both textual representation and whether the file is included at all. Cargo's lockfile format has changed across versions, so the written text can differ even when the selected dependency versions are identical. Cargo 1.84 also began including \texttt{Cargo.\allowbreak{}lock} for library-only packages~\cite{cargo-pr-14815}; previously, the rule applied only to packages containing executables or examples. Packaging the same library project with an older and a newer Cargo version can therefore produce two archives that differ by an entire lockfile.

Cargo versions also add fields to version-control information. Cargo 1.57 introduced \texttt{path\_\allowbreak{}in\_\allowbreak{}vcs} in \texttt{.cargo\_\allowbreak{}vcs\_\allowbreak{}info.\allowbreak{}json} to record the package's location within the repository~\cite{cargo-pr-9866}. Earlier versions lack this field, so the generated files can differ even when the package directory has not changed.

Some of OSS-Rebuild's version-inference rules do not reflect actual packaging behavior. For example, if the published manifest contains only single-line arrays, OSS-Rebuild restricts candidate Cargo versions to 1.59 and earlier. However, newer Cargo versions still write single-element arrays on one line. This rule can therefore exclude a suitable newer version and select an older one instead. The selected version may not be the one actually executed, either: OSS-Rebuild sets it as the default toolchain, but a repository's \texttt{rust-\allowbreak{}toolchain} file can override that setting and cause packaging to use another version~\cite{rustup-overrides}.

To test the relationship between these differences and Cargo versions, we inspect Cargo's historical implementations to locate changes in packaging rules, then package the same set of small test packages with different Cargo versions and check for the corresponding output changes. We use these results to map artifact fields and formats to Cargo version ranges, select candidate versions that were available at publication time, and repackage with the actual toolchain fixed. Changing the version alone makes 747 releases match after stabilization. Version-related differences also disappear for some other releases, but differences caused by dependency resolution, publishers' local changes, or other factors remain.

Two further releases have manifest differences caused not by selecting the wrong version, but by nondeterministic output in the relevant Cargo version. The published and rebuilt manifests of proc-macro2 1.0.84 and plotpy 1.2.1 contain identical \texttt{[[test]]} entries in different orders. When writing automatically discovered test targets, their nightly Cargo versions use the directory-entry order returned by the filesystem without sorting it first. Thus, packaging the same source with the same version can produce different manifests when directory traversal order differs. Cargo subsequently added sorting before writing these entries~\cite{cargo-pr-13989}, making their order consistent.

\subsection{File Differences Caused by Source Commit Selection}
\label{sec:commit-selection}

For 150 releases, we confirm that OSS-Rebuild selects a commit other than the one recorded in the published package, changing the files used for packaging. These differences affect not only source files and documentation but also the generated manifest and lockfile, as shown in Table~\ref{tab:commits}.

\begin{table}[!t]
\caption{Packaged-file differences caused by source commit selection}
\label{tab:commits}
\centering
\footnotesize
\begin{tabularx}{\linewidth}{@{\extracolsep{0pt plus 1pt}}>{\hsize=.83\hsize}L >{\hsize=1.17\hsize}L r@{}}
\toprule
Affected component & Main observations & Releases \\
\midrule
Project files, including \texttt{Cargo.\allowbreak{}toml.\allowbreak{}orig} & File additions, deletions, or content differences & 121 \\
\texttt{Cargo.\allowbreak{}toml} & Differences in the original manifest lead to differences in the generated manifest for publication & 79 \\
\texttt{Cargo.\allowbreak{}lock} & Differences in lockfile presence or contents & 39 \\
\bottomrule
\end{tabularx}
\end{table}

A release can have more than one type of difference, so the row counts overlap.

OSS-Rebuild first searches for the commit recorded in the published package's \texttt{.cargo\_\allowbreak{}vcs\_\allowbreak{}info.\allowbreak{}json}. If it finds the commit, it locates the package directory, reads \texttt{Cargo.\allowbreak{}toml}, and checks whether the name and version match the release being rebuilt. If the commit is not found or the name or version differs, OSS-Rebuild tries a tag corresponding to the target version, followed by the commit that introduced that version number in the manifest's history.

For 61 of these 150 releases, a normal clone did not download the recorded commits, but GitHub still retained them. We retrieve them by requesting their commit identifiers. OSS-Rebuild did not take this additional step and instead selected other commits after the local search failed. For another 66 releases, requests using the recorded commit identifiers do not retrieve the commits from the corresponding source repositories.

The recorded commits for another 23 releases are already present in the cloned repositories, but their \texttt{Cargo.\allowbreak{}toml} files still declare an older version than the release being rebuilt. OSS-Rebuild therefore rejects these commits and finds others whose manifests declare the required version. The selected commits satisfy the version requirement but contain files that differ from those in the published packages.

We retrieve the recorded commits for the 61 releases by their identifiers and repackage them together with the Cargo version adjustments described above. For 35 releases, the rebuilt artifacts match the published artifacts after stabilization. The remaining releases still have differences caused by source checkout, dependency resolution, or publishers' local changes.

\subsection{File Differences Caused by Source Checkout and Filesystems}
\label{sec:checkout}

After a commit is selected, Git writes its files to the working directory for Cargo to read and package; this step is called checkout. Even for the same commit, content conversion during checkout and whether submodule and LFS files are retrieved affect the files Cargo actually reads. Filesystem case sensitivity also affects how Cargo finds files by name. We confirm differences caused by these factors in 617 releases, as detailed in Table~\ref{tab:checkout}.

\begin{table}[!t]
\caption{File differences caused by source checkout and filesystems}
\label{tab:checkout}
\centering
\footnotesize
\begin{tabularx}{\linewidth}{@{}L L r@{}}
\toprule
Cause & Main observations & Releases \\
\midrule
Different line-ending conversion & Files use different LF or CRLF line endings & 569 \\
Submodules not retrieved & The rebuilt package lacks files from submodules & 35 \\
LFS objects not retrieved & The rebuilt package contains pointer text instead of actual file contents & 5 \\
Content not restored by a Git encryption filter & The published package contains plaintext, while the rebuilt package contains encrypted markers & 2 \\
Different filesystem case-sensitivity rules & Differences in additional README inclusion and the manifest's README configuration & 20 \\
\bottomrule
\end{tabularx}
\end{table}

A release can have more than one type of difference, so the row counts overlap.

Line endings are the most common difference. LF and CRLF both represent a line break, but CRLF uses one more byte than LF. Depending on its configuration, Git can convert the repository's LF line endings to CRLF, commonly used on Windows, during checkout~\cite{git-attributes}. The same text may therefore use CRLF in the publisher's working directory and LF in the rebuilder's. Cargo preserves these line endings when reading source files, documentation, and the original manifest from disk, so both project files and \texttt{Cargo.\allowbreak{}toml.\allowbreak{}orig} can differ in this way.

Some published packages contain both CRLF and LF files, or even mix the two within a file. Git can convert existing files to CRLF during checkout, but Cargo and other tools may subsequently create files or modify manifests using LF. This new content does not automatically undergo Git's line-ending conversion again. As a result, files in the same directory can have different line endings, and LF lines can be inserted into existing CRLF files. Line endings at publication time thus depend not only on checkout settings but also on file creation and modification after checkout.

Submodules cause missing-file differences. A Git submodule allows a project directory to contain files from another repository. The main repository records the submodule's commit identifier rather than storing its files directly~\cite{git-submodules}. After checking out the main repository, the submodule must be initialized and the contents of the recorded commit retrieved. In these cases, the publisher's submodule directories contain files that Cargo includes in the published package. OSS-Rebuild does not complete this step, leaving those files absent from the rebuilt package.

In the LFS cases, the files are present, but pointer text replaces their actual contents. Git LFS stores a few lines of text identifying a large file in the repository, while keeping its contents on an LFS server for separate retrieval by the LFS client~\cite{git-lfs-spec}. The publisher's working directory and published package contain the actual file. OSS-Rebuild does not retrieve the corresponding LFS object and instead packages the pointer text stored in the repository.

Another content conversion comes from a Git encryption filter~\cite{git-attributes}. The publisher's dracon-warden filter encrypts suspected secrets when files are stored in the repository and decrypts them during checkout. In two releases, it incorrectly identifies part of a test function name as a secret. The repository therefore stores an encrypted marker, while the publisher's working directory and published package contain plaintext. Retrieving the repository does not also configure the filter and its decryption keys, so OSS-Rebuild does not restore the plaintext and retains the encrypted markers in the rebuilt package.

The README differences are caused by filename case. When automatically detecting a README, Cargo looks for \texttt{README.\allowbreak{}md}, but these repositories contain \texttt{readme.\allowbreak{}md}. On case-insensitive filesystems, as commonly configured on macOS and Windows, both names resolve to the same file. Cargo therefore detects a README and writes \mbox{\texttt{readme = "README.\allowbreak{}md"}} into the manifest for publication.

Cargo then checks whether the README specified in the manifest is already in the list of files to package. The list retains the actual filename, \texttt{readme.\allowbreak{}md}. This check requires an exact case match, so Cargo does not find \texttt{README.\allowbreak{}md} and concludes that it must add the file to the archive. When Cargo reads \texttt{README.\allowbreak{}md} from disk, the filesystem returns the contents of the same \texttt{readme.\allowbreak{}md} file. Thus, a single file on disk produces two archive entries, \texttt{readme.\allowbreak{}md} and \texttt{README.\allowbreak{}md}, with identical contents.

The Linux filesystem used by OSS-Rebuild is case-sensitive, so Cargo's initial lookup of \texttt{README.\allowbreak{}md} fails. The rebuilt package retains \texttt{readme.\allowbreak{}md} but does not add \texttt{README.\allowbreak{}md}, and the generated manifest lacks the corresponding \mbox{\texttt{readme = "README.\allowbreak{}md"}} setting.

For 154 releases whose project files uniformly use CRLF, we adjust Git's checkout settings so that rebuilt text files also use CRLF. After repackaging, 107 match the published artifacts after stabilization. Initializing and checking out submodules makes 18 of the 35 relevant releases match after stabilization. Retrieving LFS objects makes 1 further release match after stabilization.

\subsection{Lockfile Differences Caused by Dependency Resolution}
\label{sec:dependencies}

For 637 releases, we confirm that the published and rebuilt packages' \texttt{Cargo.\allowbreak{}lock} files can lock different versions even when their dependency declarations are identical. These differences relate to the dependency versions available during resolution and the lockfile present before packaging. Table~\ref{tab:dependencies} summarizes the findings.

\begin{table}[!t]
\caption{Rebuild validation of dependency resolution differences}
\label{tab:dependencies}
\centering
\footnotesize
\begin{tabularx}{\linewidth}{@{}L r@{}}
\toprule
Factor & Releases \\
\midrule
Registry index time & 93 \\
Lockfile present before packaging & 544 \\
\bottomrule
\end{tabularx}
\end{table}

Registry indexes from different times can expose different dependency versions to Cargo. OSS-Rebuild searches for a historical index using the published package's lockfile, but its checks can miss required versions. For example, when a lockfile records several versions of the same package, OSS-Rebuild checks only the first, not the later versions. If the first version exists, other versions not yet present in the index may also be treated as available, allowing an index that lacks required versions to pass the check. We determine when these dependency versions entered the index, adjust the historical index, and repackage. For 93 releases, the generated lockfiles match those in the published packages.

Another source of differences is the publisher's existing local \texttt{Cargo.\allowbreak{}lock}. During development, this file may have been updated multiple times under different registry states. When developers add new dependencies or update some existing ones, Cargo generally retains other locked versions that still satisfy the requirements. The lockfile used for publication can therefore combine versions retained from earlier resolutions with versions added later, rather than correspond to a fresh resolution at any single point in time. If the source repository does not preserve the lockfile used for packaging, resolving dependencies again during rebuilding can select different versions.

To test the effect of an existing lockfile, we extract \texttt{Cargo.\allowbreak{}lock} from the published package and place it in the source directory used for rebuilding. Keeping the source code, Cargo version, dependency index, and other conditions unchanged, we repackage and obtain matching lockfiles for 544 releases. Of these, 444 entire artifacts match after stabilization, while the remaining 100 retain differences outside the lockfile.

\subsection{File Differences Caused by Publishers' Local Environments and Packaging Practices}
\label{sec:local-environment}

At packaging time, the publisher may have uncommitted file changes, additional example files, or workspace configuration outside the repository. Publication command arguments and the directory from which the command is run can also affect Cargo's output. We identify related differences in 219 releases, as detailed in Table~\ref{tab:local}.

\begin{table}[!t]
\caption{Differences related to publishers' local environments and packaging practices}
\label{tab:local}
\centering
\footnotesize
\begin{tabularx}{\linewidth}{@{}L L r@{}}
\toprule
Factor & Main observations & Releases \\
\midrule
Locally added or modified files & Additional project files or changes to source files, documentation, or the original manifest & 182 \\
Packaging practices in release scripts & Differences in whether \texttt{.cargo\_\allowbreak{}vcs\_\allowbreak{}info.\allowbreak{}json} is generated & 35 \\
Local example files excluded from the archive & Differences in whether \texttt{Cargo.\allowbreak{}lock} is included & 7 \\
Workspace configuration used during packaging & Different \texttt{resolver} settings in the manifest for publication & 6 \\
\bottomrule
\end{tabularx}
\end{table}

A release can have more than one type of difference, so the row counts overlap.

Cargo reads the working directory on the publisher's disk rather than directly packaging files from a Git commit. Comparing published packages, repository files, and rebuilt output shows that some published packages contain source files or documentation absent from the commit, while others contain changes to existing files. Checking out the commit retrieves the files it stores, not the additional files and modifications present at publication time. Starting with Cargo 1.81, \texttt{dirty: true} in the generated \texttt{.cargo\_\allowbreak{}vcs\_\allowbreak{}info.\allowbreak{}json} records uncommitted changes detected by Cargo~\cite{cargo-pr-13960}; some published packages retain this marker.

Release scripts in the repositories show two further packaging practices that affect version-control information. Scripts for 32 releases add \texttt{-{}-allow-\allowbreak{}dirty} to the publication command, allowing packaging with uncommitted changes. Before Cargo 1.81, this option also suppresses generation of \texttt{.cargo\_\allowbreak{}vcs\_\allowbreak{}info.\allowbreak{}json}, even when the working directory is clean~\cite{cargo-pr-13960}. Scripts for another 3 releases copy project files into a newly created temporary directory and run \texttt{cargo publish} there. The temporary directory contains only the copied project files, not the original repository's Git information, so Cargo does not generate the version-control file. All 35 published packages lack this file, whereas OSS-Rebuild generates it by packaging in the Git checkout directory with its own invocation.

Local files excluded from the archive can still affect Cargo's decisions. When detecting example targets, Cargo checks files on disk, including examples ignored by Git. Extra example files can therefore change packaging output in Cargo versions whose lockfile-inclusion rule depends on whether the project contains executables or examples. We add Git-ignored example files to source copies for 7 releases and inspect the change in the packaging file list: the new examples remain excluded, but \texttt{Cargo.\allowbreak{}lock} changes from excluded to included.

Workspace configuration outside the repository can also affect the manifest for publication. If a repository is located beneath another workspace directory, Cargo can read configuration from the parent directory's manifest. Its \texttt{resolver} setting specifies the version of dependency resolution rules to use. When generating a member's manifest for publication, Cargo must write this setting into the manifest so that the member uses the same resolution rules outside the workspace. A standalone checkout of the repository lacks this parent configuration and can therefore produce a different manifest. We adjust the workspace or \texttt{resolver} settings used to package 6 releases. After repackaging, the generated manifests match those in the published packages.

%% file: sections/06-discussion.tex
\section{Discussion}
\label{sec:discussion}

For crate developers and maintainers, some of the obstacles found in this study can be avoided at publication time. What a rebuilder needs is the source code and the packaging conditions at publication. Registering the repository URL in the manifest lets a rebuilder find the repository. Publishing from a working directory whose changes are committed and pushed makes the code in the repository the same as the code in the package. Committing the lockfile used at publication lets a rebuild lock the same dependency versions. These are publishing habits and require no additional tools.

For the maintainers of OSS-Rebuild, most failures and differences arise in the tool's inference and execution, and all of these can be fixed. When retrieving the source, a recorded commit that a normal clone does not download should be requested from the repository by its identifier, and submodules and LFS objects should be fetched as well. When selecting the toolchain, the current heuristics choose inaccurately. Replacing them with the mapping between manifest fields and formats and Cargo version ranges compiled in Section~\ref{sec:rq2} selects the correct Cargo version, and the built-in Rust release table must also keep up with recent versions. When preparing the dependency index, the historical index should not be trimmed by the published package's lockfile. When collecting the artifact, it should be taken from the actual output directory. Such problems are not limited to these. We have reported all those we found to the maintainers and submitted fixes as pull requests, 28 of which have been merged. The tool could also consider rebuilding with files taken from the published artifact, such as putting back the lockfile used at publication. Doing so in this study made a further set of releases match in full.

The reporting of OSS-Rebuild should also be improved. Among failed runs, those caused by insufficient public information, such as a missing repository URL, should be marked separately, since the tool cannot resolve them. Rebuilds completed only with files taken from the published artifact show that the public source code together with those files can generate the artifact, not that the public source code alone can, and the results must distinguish them. For releases that still do not match, the report should not stop at a mismatch verdict but state which files differ, so that users need only examine additions, deletions, and changes to project files. Whether their content is suspicious still requires manual review.

For the maintainers of Cargo, several recent changes have already made archives easier to verify: since 1.57 the version-control information records the package's path within the repository~\cite{cargo-pr-9866}, since 1.81 it records whether the working directory had uncommitted changes~\cite{cargo-pr-13960}, and since 1.84 the lockfile is always included~\cite{cargo-pr-14815}. Two further steps would follow the same direction. One is to record the Cargo version used for packaging: it is the most common cause of differences, yet no field in the archive records it, and rebuilders can only infer it. The other is to make the packaging output depend only on the files included in the archive. At present, example files ignored by Git affect whether the lockfile is included, and README detection varies with whether the filesystem is case-sensitive. Neither can be recovered from the repository by a rebuilder.

Our findings can support further research. For the 182 releases whose published artifacts contain content absent from the repository, what that content is and whether it is harmless deserve individual analysis. Why publishers package uncommitted changes deserves to be learned from the publishers themselves. This study verifies only the source archive. Whether the artifacts compiled from a crate can be reproduced is the next question.

%% file: sections/07-threats-to-validity.tex
\section{Threats to Validity}
\label{sec:threats}

In terms of construct validity, failed releases show only where a run stopped. A run terminates at the first obstacle it encounters, so we cannot observe whether rebuilding would complete, or whether its result would match, once that obstacle is removed. Table~\ref{tab:obstacles} therefore shows how many runs each obstacle stopped, not how many additional reproductions removing these obstacles would yield.

In terms of internal validity, the cause attribution in RQ2 may be incorrect. We tested every cause for which a controlled condition could be constructed by adjusting packaging conditions and repackaging; causes such as local changes cannot be tested in this way and can only be judged by comparing published artifacts, commits, and repository history.

In terms of external validity, we used only one fixed version of OSS-Rebuild. The RQ1 figures describe what automated rebuilding with this version can achieve, not how many published artifacts on crates.io can themselves be reproduced; other tools or later versions of OSS-Rebuild may yield different results.

%% file: sections/08-related-work.tex
\section{Related Work}
\label{sec:related-work}

Research on reproducible builds asks whether the build process itself is deterministic when its inputs are known. Linux distributions satisfy this premise: the distribution records the build inputs itself; Debian, for example, records the source version and the versions of all build dependencies in a \texttt{.buildinfo} file~\cite{lamb2022reproducible}. The practice of reproducible builds has been driven by the Reproducible Builds project~\cite{lamb2022reproducible,fourne2023flossing}, and most related studies have also been conducted in these distributions. Bajaj et al.~\cite{bajaj2023unreproducible} analyzed the causes of unreproducible builds in Debian and Arch Linux and the time taken to fix them, Ren et al.~\cite{ren2018reploc,ren2019reptrace,ren2022repfix} proposed methods for automatically localizing and patching such problems, and Malka et al.~\cite{malka2025nix} rebuilt more than 700,000 packages from nixpkgs, the package repository of NixOS, between 2017 and 2023, with bitwise reproducibility rates between 69\% and 91\% depending on the year. Benedetti et al.~\cite{benedetti2025reproducible} extended such measurements to six language package ecosystems, repeatedly packaging the same source while varying environmental factors such as time and file order. The results differ widely across ecosystems: all sampled Cargo and npm packages were reproducible, whereas only 2.1\%, 12.2\%, and 0\% of Maven, PyPI, and RubyGems packages were, mainly because the package managers handle timestamps and file permissions differently. They also point out that reproducible packaging is only a prerequisite, and that comparing a locally built artifact with the published artifact is a different question. This paper studies the latter. Under their experimental conditions, Cargo produced the same output on every packaging run; when we rebuild the published artifacts on crates.io from public source code, only 10.3\% of 20,000 releases yield a byte-identical rebuilt artifact.

The reason is that the inputs are no longer known here: which source version and which build conditions a published artifact was produced with are usually not fully recorded~\cite{solarin2026verifiability}, so the rebuilder must first recover them. Recovering the source has been studied on its own: py2src~\cite{vu2021py2src} and PyRadar~\cite{gao2024pyradar} recover and validate source repositories for PyPI packages, and PyRadar also found that registry metadata may lack repository information or point to the wrong repository. As for build conditions, de Carn\'e de Carnavalet and Mannan~\cite{carnavalet2014verifiable} manually reconstructed the build environment of the encryption tool TrueCrypt, recompiled it, and verified its official binaries; they found that the compiled output depends on many parameters of the build environment, and that compiler toolchains were never designed for verifiability. Later studies rebuilt published artifacts from registries for npm~\cite{goswami2020npm}, PyPI~\cite{dietrich2026snakeoil}, and Maven~\cite{keshani2024aroma,hassanshahi2025macaron}, and all found that the difficulty lies in restoring the build conditions at publication: the versions of dependencies and build tools in npm, the build backend and its version in PyPI, and the JDK version and build command in Maven. None of these verification studies covers crates.io. crates.io faces the same two difficulties in different forms. On the source side, 1,301 releases in our sample have no repository registered in the registry, the same situation PyRadar observed on PyPI. On the build-condition side, the most common cause of differences is the Cargo version: different versions generate different manifests for publication, lockfiles, and version-control information, and unlike PyPI wheels, crate archives do not record the tool version used for packaging, so it can only be inferred. The same holds for dependency versions: in npm they determine the built code, whereas on crates.io they are written directly into the lockfile in the published artifact; when the repository does not preserve this lockfile, resolving again may select a different set of versions.

To bypass the difficulty of restoring build conditions, one can also skip rebuilding and compare the published package directly with the source repository. LastPyMile~\cite{vu2021lastpymile} checks whether the files and lines of code in a PyPI package appear in its source repository, and found many such differences in popular packages, not all of which can be attributed to malicious injection. However, files generated during packaging have no counterpart in the repository, so direct comparison cannot check them; that is why we repackage.

When the bytes differ after rebuilding, a common approach is to relax the judgment and treat harmless differences as equivalent. When OSS-Rebuild decides whether two artifacts match, it first standardizes archive metadata such as timestamps~\cite{ossrebuild-repo}. Dietrich et al.~\cite{dietrich2025levels} proposed graded levels of equivalence for Java binaries, of which byte identity is only the strictest, and later designed a set of normalization rules for PyPI wheels under which many wheels with differing bytes can be judged equivalent~\cite{dietrich2026snakeoil}. Xiong et al.~\cite{xiong2022verifiability} and Sharma et al.~\cite{sharma2026canonicalization} also use normalization to eliminate such differences in Java artifacts. This paper uses raw-byte identity as the criterion for reproduction and also reports the result after standardizing archive metadata; the remaining differences are not relaxed further but analyzed one by one. With the same byte-identity criterion and the same OSS-Rebuild, Dietrich et al. obtained 10.8\% (1,131 of 10,449 releases) on PyPI~\cite{dietrich2026snakeoil}, close to our 10.3\%; among releases for which a rebuilt artifact was obtained, the figures are 19.1\% for PyPI and 32.7\% (2,054 of 6,283) for crates.io.

Concurrently with this paper, Solarin et al.~\cite{solarin2026verifiability} studied crates.io, npm, PyPI, and RubyGems with a verification pipeline of their own design, judging rebuild results at three levels, byte-identical, content-identical, and code-identical; at the most lenient level, \texttt{Cargo.\allowbreak{}lock} and \texttt{.cargo\_\allowbreak{}vcs\_\allowbreak{}info.\allowbreak{}json} are treated as metadata irrelevant to execution. Both studies show that verification is limited not only by build nondeterminism but also by source versions, build environments, and build processes that are hard to recover. The difference is that they take only the latest version of each crate on crates.io, their root-cause analysis covers 134 artifacts across the four ecosystems in total, and the causes are grouped into categories common to all ecosystems. This paper uses the existing OSS-Rebuild on historical releases sampled by download count; for releases whose bytes differ, we trace the differences to the specific rules of Cargo versions, the lockfile used at publication, checkout settings, and the publisher's local environment.

%% file: sections/09-conclusion.tex
\section{Conclusion}
\label{sec:conclusion}

We applied automated independent rebuilding to 20,000 releases sampled from crates.io, stratified by download count, and analyzed each difference between the rebuilt and published artifacts. Automated independent rebuilding currently reproduces only 10.3\% of the published artifacts; most attempts stop while locating the source code, determining the toolchain, or preparing the dependency index, without reaching comparison. Among the compared artifacts whose bytes differ, about 40\% differ only in archive properties, such as timestamps, or in the recorded commit identifier. Most of the remaining file differences arise because the packaging conditions used for rebuilding differ from those at publication, most commonly in the Cargo version, followed by dependency resolution and checkout settings; a small share arises from files and modifications that exist only in the publisher's working directory. These results indicate that verifying published artifacts on crates.io through independent rebuilding is limited mainly by the difficulty of recovering the packaging conditions at publication: public information does not fully record these conditions, and the rebuilding tool fails to infer them accurately.

%% file: sections/10-data-availability.tex
\section{Data Availability}
\label{sec:data-availability}

The replication package for this paper is available at \url{https://anonymous.4open.science/r/artifact-9f2e6c7a/}.
The replication package contains basic information about the 20,000 sampled releases, together with the rebuild outcome and OSS-Rebuild execution record for each release.
For failed releases, it provides execution-obstacle classifications and build-failure logs.
For differences between rebuilt and published artifacts, it provides difference-location records, cause classifications, and validation records, including the conditions adjusted and the repackaging results.
Running \texttt{python3 summarize.py} from the package root recomputes the summary statistics reported in the paper.